\documentclass[shortAfour,sageh,times]{sagej}
\usepackage[hidelinks]{hyperref}
\usepackage[multiple]{footmisc}
\usepackage{pdflscape}
\usepackage{moreverb,url}
\usepackage{pifont}
\usepackage{graphicx}
\usepackage[colorlinks,bookmarksopen,bookmarksnumbered,citecolor=red,urlcolor=red],
\usepackage[T1]{fontenc}
\usepackage[utf8]{inputenc}
\usepackage{enumitem}
\usepackage{listings}
\usepackage{marvosym}
\usepackage{array}
\usepackage{booktabs}
\usepackage{tabularx}
\usepackage{xcolor}
\definecolor{lightgray}{gray}{0.96}
\definecolor{darkgreen}{rgb}{0.0,0.35,0.0}
\usepackage{makecell}
\usepackage{tikz}
\usepackage{natbib} 
\usepackage{caption}
\usetikzlibrary{positioning, arrows.meta, shapes.geometric}
\lstdefinelanguage{SPARQL}{
  morekeywords={SELECT,WHERE,FILTER,OPTIONAL,PREFIX,ORDER,BY,ASC,DESC,LIMIT,GROUP,COUNT,AS,a},
  sensitive=true,
  morecomment=[l]{\#},
  morestring=[b]"
}

\lstdefinelanguage{Turtle}{
  morekeywords={@prefix,@base,a},
  sensitive=true,
  morecomment=[l]{\#},
  morestring=[b]"
}

\newcommand\BibTeX{{\rmfamily B\kern-.05em \textsc{i\kern-.025em b}\kern-.08em
T\kern-.1667em\lower.7ex\hbox{E}\kern-.125emX}}

\def\volumeyear{2026}

\begin{document}

\runninghead{Lourenço et al.}

\title{AMISecOnto: An Ontology-Driven Framework for NIS2-Aligned Cybersecurity Analysis in Academic Management Information Systems}

\author{Bruno Lourenço\affilnum{1,3,6}, Cátia Vaz\affilnum{3,4}, Alexandre P. Francisco\affilnum{1,3}, Pedro Adão\affilnum{1,5}, Antonio Goncalves\affilnum{3,6}, Mario Monteiro Marques\affilnum{6} and João F. Ferreira\affilnum{2,3}}

\affiliation{
\affilnum{1}Instituto Superior Técnico (IST), Universidade de Lisboa, Lisboa, Portugal\\
\affilnum{2}Faculdade de Engenharia da Universidade do Porto (FEUP), Porto, Portugal\\
\affilnum{3}Instituto de Engenharia de Sistemas e Computadores - Investigação e Desenvolvimento (INESC-ID), Lisboa, Portugal\\
\affilnum{4}Instituto Superior de Engenharia de Lisboa, Universidade Politécnica de Lisboa, Portugal\\
\affilnum{5}Instituto de Telecomunicações, Lisboa, Portugal\\
\affilnum{6}Centro de Investigação Naval (CINAV), Portuguese Naval Academy, Almada, Portugal
}
\corrauth{Bruno Louren\c{c}o, Instituto de Engenharia de Sistemas e Computadores -
Investiga\c{c}\~ao e Desenvolvimento (INESC-ID), Rua Alves Redol 9, Lisboa, Portugal}
\email{bohlourenco@gmail.com}

\begin{abstract}
Academic management information systems (AMIS) hold critical institutional data and, since some European Member States have extended the NIS2 Directive to education, these systems are now subject to its cybersecurity risk-management and incident-reporting obligations. However, the evidence needed for compliance, such as logs, software inventories, and vulnerability
records, is heterogeneous, source-specific, and semantically disconnected. This paper presents AMISecOnto, an ontology that provides the semantic schema of a cybersecurity knowledge graph for AMIS. Its core categories are aligned with DOLCE and PROV-O, while asset modelling reuses ITSMO and risk modelling
reuses the ROSE risk-treatment pattern. Five modules, namely asset, log and event, vulnerability, risk analysis, and software supply chain, connect runtime evidence to vulnerability intelligence and to the risk-management obligations of NIS2 Article~21. This supports the perception and
comprehension levels of Endsley's situation awareness model and provides the semantic basis for projection. The ontology defines 168 classes, 150 object properties, and 104 data properties. It was evaluated on a synthetic F\'{e}nixEdu log corpus, combined with NVD vulnerability records, and validated against twelve SPARQL competency questions.
\end{abstract}

\keywords{Academic management information systems, FénixEdu, Ontologies, Knowledge graphs, Semantic log analysis, Vulnerabilities, NIS2}

\maketitle

\section{Introduction}
Higher education institutions rely on academic management information systems
(AMIS) for student records, enrolment, assessment and authentication. Holding
personal data, exposed to institutional networks and often the Internet, and
used daily by thousands of people, these systems are high-value targets.
NIS2~\citep{nis2} lets Member States extend its scope to education
(Article~2(5)(b)), and Portugal has done so: Decree-Law
125/2025~\citep{rjc2025}, in force since April 2026, covers higher education
institutions regardless of size. It requires risk analysis, incident handling
and supply-chain security (Article~21), and a notification within 72~hours of a significant incident that assesses its severity and impact (Article~23). This
means establishing what happened, which systems were affected, and whether a
known vulnerability was involved.
Consider a failed SSH authentication on a host, followed later by a successful \texttt{sudo} by the same account on that host. The two entries come from different logs. Deciding that they concern the same host and account requires a single queryable representation that relates each entry to the host and the user it is about, while keeping the entry traceable to its source. The same separation applies to a vulnerability: a CVE entry is a record published by a registry~\citep{mitre_cve,smith2015aboutness}, whereas the vulnerability lies in a deployed component~\citep{oliveira2022ontology}; one entry may map to many components or to none~\citep{cheikes2011cpe,dong2019towards}, and its CVSS score is an assessment that may differ across sources~\citep{first2023cvss,anwar2021cleaning}.
Existing cybersecurity ontologies and standards do not always distinguish
entities (e.g.,\ hosts, accounts, software components), the events they
participate in (e.g.,\ logins, package installations), and the records that
describe them (e.g.,\ log entries, CVE entries, CVSS scores)
\citep{oliveira2023boosting, adams2026maeco}. The more of these distinctions a
representation makes, the more its reasoning rests on the situation reported
rather than on the format of each source. This paper presents AMISecOnto, an OWL~2 ontology providing the schema of a cybersecurity knowledge graph for AMIS. Aligned with DOLCE~\citep{borgo2022dolce} and PROV-O~\citep{lebo2013prov}, it reuses ITSMO~\citep{fagnoni2026itsmo} for assets and ROSE~\citep{oliveira2022ontology} for risk. Its five modules (\textit{asset}, \textit{log and event}, \textit{vulnerability}, \textit{risk
analysis} and \textit{software supply chain}) unify log analysis, vulnerability
management and provenance, linking runtime evidence to vulnerability
intelligence and NIS2 Article~21 obligations. Hosts, accounts and software components are modelled separately from the events and vulnerabilities concerning them, so entries from different logs correlate through shared entities, and answers remain traceable to their source. In Endsley's terms~\citep{endsley_sa_1988}, this supports perception and comprehension and grounds projection.

\section{Related Work}

Knowledge graphs are widely used to integrate security data, including logs. SLOGERT~\citep{ekelhart_slogert_2021} turns raw log lines into events linked to users, hosts and addresses, and KRYSTAL~\citep{kurniawan2022krystal} uses this representation to reconstruct attacks, interpret structured logs against an ontology~\citep{nimbalkar_semantic_interpretation}. SemanticLog~\citep{zhang2025semanticlog} and SemParser~\citep{huo_semparser} recover the meaning of log tokens but produce no ontology, while large language models~\citep{lourenco2025structuring} could help populate one.
System-independent resources include UCO~\citep{syed2016uco}, STIX and TAXII~\citep{stix_intro,taxii_intro}, MITRE ATT\&CK~\citep{mitre_attack}, D3FEND~\citep{kaloroumakis2021d3fend} and the SEPSES knowledge graph~\citep{kiesling2019sepses}. Surveys~\citep{sikos_cybersecurity_knowledge_graphs,alavizadeh_csa_survey} show they focus on threat intelligence, describing vulnerabilities and attacks in general rather than runtime evidence about a specific system. Few commit to a foundational ontology: CRATELO~\citep{oltramari2014building} builds on DOLCE-SPRAY, and ROSE~\citep{oliveira2022ontology} models vulnerabilities in UFO as dispositions manifested in risk events. Work on information artifacts separates a record from the occurrence it is about~\citep{kaloroumakis2021d3fend}, and software ontologies separate a program from its copies and executions~\citep{irmak2013software,wang2014towards}. These strands remain separate: log knowledge graphs omit vulnerabilities and components, vulnerability knowledge graphs ignore deployment context, and CRATELO and ROSE have not been applied to logs. AMISecOnto unites them for AMIS, adding operational evidence to STIX/TAXII and ATT\&CK. It provides (i)~alignments with DOLCE~\citep{borgo2022dolce}, PROV-O~\citep{lebo2013prov}, FOAF~\citep{brickley2005foaf} and ITSMO; (ii)~a hierarchy of application, security and system log events; (iii)~properties such as \texttt{relatedToVulnerability} and \texttt{isObservedIn}; and (iv)~ROSE-based risk analysis supporting NIS2 Article~21~\citep{nis2}.

\section{The FénixEdu Ecosystem}
\label{sec:fenixproj}

The FénixEdu project~\citep{fenixedu_project}, initiated at Instituto Superior
Técnico (IST), provides open-source academic management platforms supporting
enrolment, academic workflows, administration and authentication. Originally a
Java web application with a relational database, it grew to over 900 domain
classes~\citep{carvalho2008versioned}. A FénixEdu deployment produces logs at
three levels:

\paragraph{System-Level Logging.} System logs (e.g., syslog, journalctl, dpkg)
record service, process, configuration and package events. In AMISecOnto they
are subclasses of \texttt{SystemLog}; for example, \texttt{dpkg} records are
\texttt{PackageLog} entries.

\paragraph{Application-Level Logging.} Application logs record execution
traces, user actions and domain workflows, produced by front-end web servers,
Tomcat (Catalina), SLF4J/Logback and Bennu, the FénixEdu application framework.
In AMISecOnto they are subclasses of \texttt{ApplicationLog}:
\texttt{AccessLog} for HTTP requests, \texttt{ErrorLog} for application errors,
and \texttt{CatalinaLog}, a \texttt{ContainerLog}, for the servlet container.

\paragraph{Security-Level Logging.} Security logs (e.g., SSH, sudo, su, auditd)
record authentication, authorization, privilege use and policy violations, and
correlating them with application and system logs links user activity to system
events. In AMISecOnto they are subclasses of \texttt{SecurityLog}:
\texttt{AuthenticationLog}, which groups \texttt{SshLog} and \texttt{SudoLog},
and \texttt{AuditLog} for kernel audit records.

\section{Ontology Engineering and Design of AMISecOnto}
\label{sec:Ontoeng}

This section presents the methodology and sources behind AMISecOnto, an overview of its size and reused ontologies, and its five modules and how they connect.

\subsection{Methodology}
\label{sec:methodology}

AMISecOnto was developed with the Linked Open Terms (LOT) methodology~\citep{povedavillalon2022lot}, covering requirements specification, implementation and publication. Requirements were elicited from an expert team of IST managers and FénixEdu developers, and from a survey on log processing in AMIS\footnote{\url{https://github.com/bohlourenco/AMISecOnto/blob/main/SURVEYLogProcessingAMIS.pdf}} sent to AMIS teams at Portuguese universities. These inputs were consolidated into the competency questions (CQs) used to verify the ontology. 
\begin{figure}[!th]
    \centering
    \includegraphics[width=0.8\textwidth]{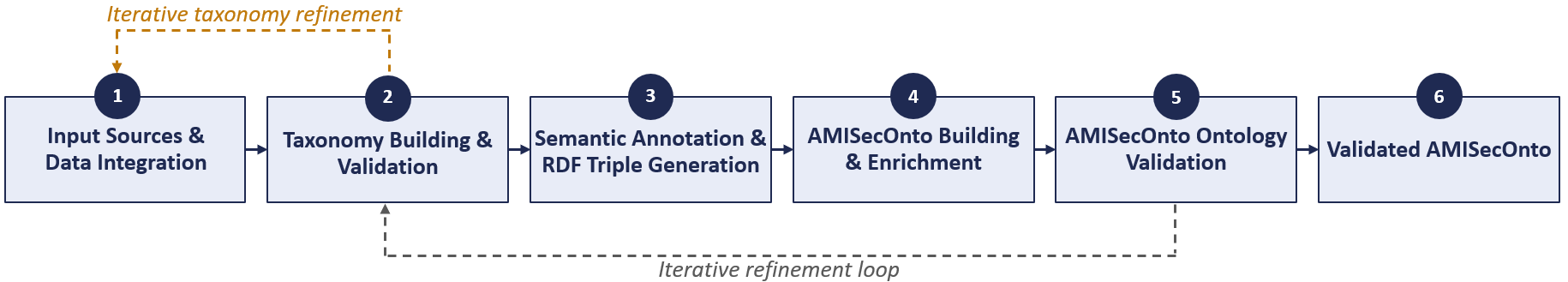}
    \caption{AMISecOnto development workflow: \textbf{(1)}~input sources and data integration (literature, F\'{e}nixEdu logs and NVD vulnerability records); \textbf{(2)}~taxonomy building and validation; \textbf{(3)}~semantic annotation and RDF triple generation; \textbf{(4)}~AMISecOnto building and enrichment; \textbf{(5)}~ontology validation; and \textbf{(6)}~the validated AMISecOnto. Dashed arrows show the iterative taxonomy refinement (2\,$\rightarrow$\,1) and the refinement loop from validation back to the taxonomy (5\,$\rightarrow$\,2).}
    \label{fig:amiseconto-pipeline}
\end{figure}
Figure~\ref{fig:amiseconto-pipeline} shows the workflow, which draws on three sources: a literature review of cybersecurity ontologies and semantic log analysis~\citep{lourenco2025structuring}, F\'{e}nixEdu log and dependency files, and National Vulnerability Database (NVD) records\footnote{\url{https://nvd.nist.gov/vuln}}. From these, a domain taxonomy of components, events and vulnerabilities was defined and refined iteratively. Entities and relationships extracted from the logs and vulnerability records were used to populate the ontology, and gaps found in this process, such as missing classes and properties, were fed back into the taxonomy. 
The resulting ontology was aligned with DOLCE, gUFO, PROV-O, FOAF and ITSMO, and its risk module reuses ROSE through its OWL implementation, ROSE-DL. AMISecOnto combines DOLCE \citep{borgo2022dolce} with UFO, the latter through
gUFO \citep{almeida2019gufo}, on which ROSE-DL is built. The two are compatible on the points that matter here: both distinguish endurants from perdurants, and both separate an individual quality from its value in a quality space, so DOLCE's qualities and regions correspond to UFO's qualities
and quality values \citep{guizzardi2022ufo}. Because DOLCE lacks a category for dispositions, vulnerabilities are modelled with UFO as
\texttt{rose:Vulnerability}, an intrinsic mode (\texttt{gufo:IntrinsicMode}) inhering in the component at risk. Subclass axioms place AMISecOnto classes under these categories (see \hyperref[sec:modeling-choices]{Modelling Choices}).
Each iteration was validated in two ways. Consistency was checked with HermiT and Pellet in Prot\'{e}g\'{e}, and coverage by running the CQs as SPARQL queries over the populated ontology. Findings from either check were fed back into the taxonomy (Fig.~\ref{fig:amiseconto-pipeline}, 5\,$\rightarrow$\,2), repeating the cycle until every competency question was
answered.

\subsection{Overview}
\label{sec:overview}

AMISecOnto defines 75 classes, 83 object properties, and 104 data properties in its own namespace. With reused modules, the complete ontology comprises 168 classes, 150 object properties, and 104 data properties (2,188 axioms: 918
logical axioms and 515 declarations), as summarised in
Table~\ref{tab:ontologies-metadata}. DOLCE-Lite, PROV-O, ITSMO, and FOAF are
reused through lightweight alignments: only the required entities are declared
in a separate module, and AMISecOnto classes subclass them.
ROSE~\citep{oliveira2022ontology} is reused through ROSE-DL, our gUFO-based
OWL~2~DL rendering of ROSE, which keeps AMISecOnto processable by standard DL
reasoners. All data properties are defined natively in AMISecOnto.

\begin{table}[t]
\centering
\caption{Ontology metadata: entities declared in AMISecOnto and ROSE-DL
(including its gUFO entities), and the subset reused from the other ontologies
via the alignment module.}
\label{tab:ontologies-metadata}
\footnotesize
\setlength{\tabcolsep}{4pt}
\begin{tabular}{lccc}
\toprule
\textbf{Ontology} & \textbf{Classes} & \textbf{Object\ properties} & \textbf{Data properties} \\
\midrule
DOLCE-Lite$^{*}$ & 6  & 15 & 0   \\
PROV-O$^{*}$     & 3  & 0  & 0   \\
ITSMO$^{*}$      & 4  & 5  & 0   \\
FOAF$^{*}$       & 1  & 0  & 0   \\
ROSE-DL$^{**}$   & 79 & 47 & 0   \\
AMISecOnto       & 75 & 83 & 104 \\
\midrule
\textbf{Total}   & \textbf{168} & \textbf{150} & \textbf{104} \\
\bottomrule
\multicolumn{4}{l}{\scriptsize $^{*}$Reused subset only.} \\
\multicolumn{4}{l}{\scriptsize $^{**}$Reused subset, refined to be DL.}
\end{tabular}
\end{table}

\begin{figure*}[t]
    \centering
    \includegraphics[width=0.8\textwidth]{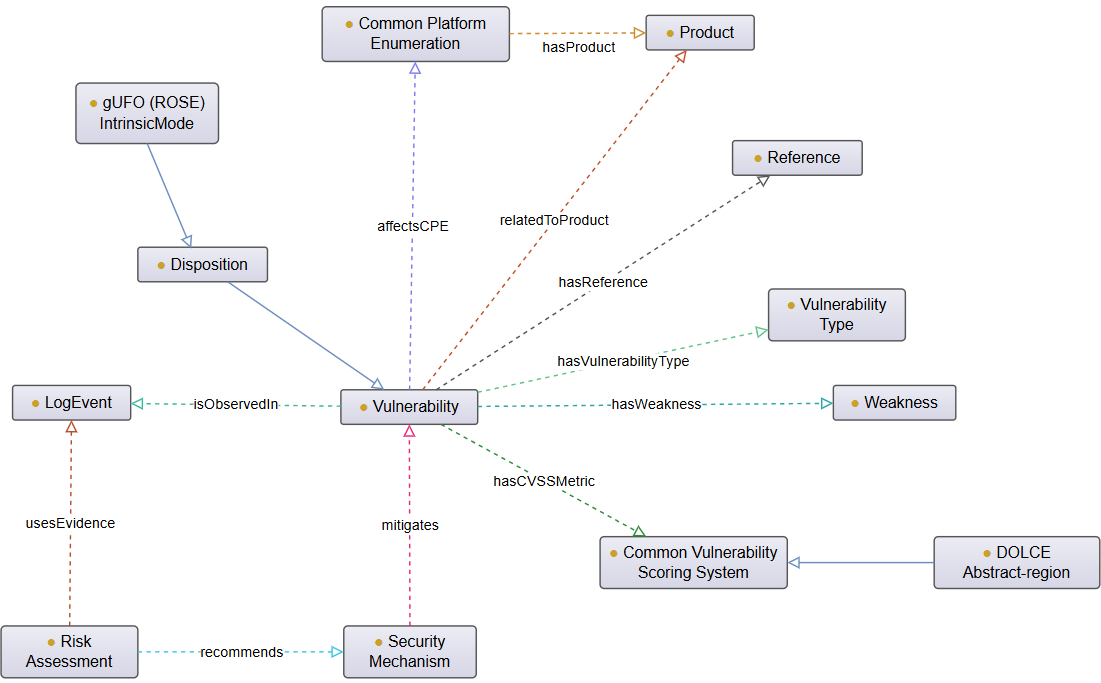}
    \caption{Partial view of the Vulnerability module.\texttt{Vulnerability} specialises \texttt{rose:Disposition}, a \texttt{gufo:IntrinsicMode}. A vulnerability has a type (\texttt{hasVulnerabilityType}), a weakness (\texttt{hasWeakness}), references (\texttt{hasReference}) and CVSS metrics (\texttt{hasCVSSMetric}), whose values are DOLCE abstract regions. It affects platforms (\texttt{affectsCPE}), each identifying a \texttt{Product} (\texttt{hasProduct}), and is linked to the product directly (\texttt{relatedToProduct}). It is observed in log events
(\texttt{isObservedIn}) and mitigated by security mechanisms (\texttt{mitigates}); a \texttt{RiskAssessment} uses a \texttt{LogEvent} as evidence (\texttt{usesEvidence}) and recommends a \texttt{SecurityMechanism} (\texttt{recommends}).}

    \label{fig:vulnerabilities}
\end{figure*}

AMISecOnto has five modules: \textit{Asset} extends ITSMO, \textit{Log and Event} aligns with PROV-O, \textit{Vulnerability} and \textit{Risk Analysis} build on ROSE-DL, and \textit{Software Supply-Chain} is new. A few object properties connect them, linking log events to the systems and software components they concern, and software components to the vulnerabilities affecting them. Figure~\ref{fig:vulnerabilities} partially shows the Vulnerability module; diagrams of the other modules are in the repository\footnote{\url{https://github.com/bohlourenco/AMISecOnto\#ontology-modules}}.

\paragraph{Asset.} The Asset module provides the inventory on which vulnerability and risk analysis operate. Its central class, \texttt{Asset}, specialises \texttt{itsmo:Asset} and is refined into \texttt{System}, \texttt{Application}, \texttt{SoftwareComponent}, \texttt{Process}, \texttt{Account}, and \texttt{IPAddress}. Applications are related to the systems they execute on through \texttt{runsOn}, and software components to each other through \texttt{dependsOn}. Each asset can be qualified with the ITSMO properties \texttt{itsmo:hasCriticality}, \texttt{itsmo:hasPriority}, and \texttt{itsmo:hasScope}, which support risk prioritisation.

\paragraph{Log and Event.} \texttt{Log} is specialised into \texttt{ApplicationLog}, \texttt{SecurityLog} and \texttt{SystemLog}, and \texttt{LogEvent} likewise. A log links to its producing and storing system (\texttt{producedBy}, \texttt{storedOn}) and events (\texttt{containsEvent}). Events carry attributes (\texttt{hasSourceIP}, \texttt{hasDestinationIP}, \texttt{hasUser}, \texttt{hasOutcome}, \texttt{hasIndicator}, \texttt{hasPackage}), are ordered within logs (\texttt{hasNextLogEvent}, \texttt{hasPreviousLogEvent}) and correlated across logs (\texttt{hasNextCorrelatedEvent}, \texttt{hasPreviousCorrelatedEvent}). \texttt{LogEvent} aligns with \texttt{prov:Activity}; for simplicity, each individual represents both a log entry and the event it records.

\paragraph{Vulnerability.} The module reuses the ROSE disposition \texttt{rose:Vulnerability} and describes it with vulnerability-record data (Figure~\ref{fig:vulnerabilities}): CVE identifier and source (\texttt{hasCVEId}, \texttt{hasVulnerability}), type (\texttt{hasVulnerabilityType}), CWE weakness (\texttt{hasWeakness}), references (\texttt{hasReference}), affected platforms (\texttt{affectsCPE}) and CVSS base metrics (\texttt{hasCVSSMetric}), valued as DOLCE abstract regions. Log events evidencing a vulnerability are linked via \texttt{isObservedIn}.

\paragraph{Risk Analysis.} The Risk Analysis module reuses ROSE-DL to represent risk in line with the ISO~31000 risk assessment and treatment process~\citep{iso31000-2018}. ROSE provides risks (\texttt{rose:Risk}), risk events (\texttt{rose:RiskEvent}, refined into threat and loss events), protection events, and security mechanisms (\texttt{rose:SecurityMechanism})
that counter threats. AMISecOnto adds \texttt{RiskAssessment}, which uses log
events as evidence (\texttt{usesEvidence}, \texttt{updatedBy}), assigns a \texttt{RiskLevel} derived from the vulnerability's CVSS severity
(\texttt{producesRiskLevel}), and can recommend security mechanisms (\texttt{recommends}) that mitigate vulnerabilities (\texttt{mitigates}).

\paragraph{Software Supply-Chain.} This module represents installed software and
its builds. \texttt{SystemPackage} specialises \texttt{SoftwareComponent} for
OS-managed packages (e.g., \texttt{dpkg}) installed on a system
(\texttt{installedOn}); components may be described by an SBOM
(\texttt{isDescribedBySBOM}). JAR or WAR build outputs are \texttt{Artifact}s,
linked by direct and transitive dependencies and to their system package
(\texttt{belongsToPackage}); builds are described by \texttt{Project} and
\texttt{BuildConfiguration}. A \texttt{Dependency} maps to its \texttt{Product}
(\texttt{mapsTo}), and log events and components relate to vulnerabilities
through \texttt{relatedToVulnerability}, artifacts through
\texttt{hasVulnerability}.

\subsection{Modelling Choices}
\label{sec:modeling-choices}

The alignment module declares the reused DOLCE-Lite, PROV-O, ITSMO and FOAF
terms without importing them, and bridge axioms place each AMISecOnto class
under an upper category (Table~\ref{tab:bridge-axioms}). Assets are typed by
ITSMO for management and by DOLCE for their category: accounts and IP addresses
are non-physical objects and processes are perdurants. Requests, transactions
and build steps are DOLCE events, and outcomes (\texttt{Failed},
\texttt{Successful}) are their qualities. Severity follows DOLCE's quality--region pattern: \texttt{Severity}
(\texttt{dolce:quality}) records a CVSS base score and rating, whose values lie in \texttt{SeverityLevel} (\texttt{dolce:abstract-region}: \texttt{Low} to \texttt{Critical}); \texttt{CVSSMetric}, linked via \texttt{hasCVSSMetric}, is a region of the same kind. As
\texttt{rose:Vulnerability} is a gUFO intrinsic mode, and UFO lets moments bear moments, a DOLCE quality may inhere in it, so one vulnerability can carry scores from several sources (see \hyperref[sec:discussion]{Discussion}). PROV-O provides typing only: logs and events are \texttt{prov:Activity}; hosts, systems, applications and IP addresses are \texttt{prov:Entity}; users are \texttt{prov:Agent}. Traceability uses AMISecOnto properties (\texttt{containsEvent}, \texttt{producedBy}, \texttt{storedOn}, \texttt{registersLogEvent}, \texttt{hasHost}); PROV mapping is future work.
\begin{table}[t]
\centering
\caption{Bridge axioms: upper category of AMISecOnto classes.}
\label{tab:bridge-axioms}
\scriptsize
\setlength{\tabcolsep}{3pt}
\renewcommand{\arraystretch}{0.9}
\begin{tabular}{@{}l>{\raggedright\arraybackslash}p{0.5\linewidth}@{}}
\toprule
\textbf{Upper category} & \textbf{AMISecOnto classes} \\
\midrule
\texttt{dolce:physical-object}     & Artifact, Dependency, DependencyManagementTool, Environment, Logger \\
\texttt{dolce:non-physical-object} & BuildConfiguration, Indicator, Product, Project, Reference, SBOM, Weakness \\
\texttt{dolce:event}               & BuildStep, Request, SuspiciousEvent, Transaction \\
\texttt{dolce:process}             & BuildProcess \\
\texttt{dolce:quality}             & Outcome, Severity \\
\texttt{dolce:abstract-region}     & ClassSource, CVSSMetric, SeverityLevel, Version, VersionInterval \\
\texttt{gufo:IntrinsicMode}        & \texttt{rose:Vulnerability} (via \texttt{rose:Disposition}) \\
\texttt{prov:Activity}             & LogEvent, Log \\
\texttt{prov:Entity}               & Application, CPE, Host, IPAddress, Module, System, Vendor \\
\texttt{prov:Agent}/\texttt{foaf:Person} & User \\
\texttt{itsmo:Asset}               & Asset (Account, Application, IPAddress, Process, SW Component, System) \\
\bottomrule
\end{tabular}
\end{table}
AMISecOnto was evaluated in \textit{Apache Jena Fuseki 6.1} on two datasets: production
logs from the F\'{e}nixEdu deployment at IST, which cannot be released because
of the GDPR, and a synthetic corpus, published in the AMISecOnto repository,
that reproduces the format of those logs using documentation-range IP addresses
and fictitious accounts. The synthetic corpus has 172{,}758 lines: 152{,}757
from eight logs (\texttt{access}, \texttt{error}, \texttt{catalina},
\texttt{ssh}, \texttt{sudo}, \texttt{su}, \texttt{audit}, \texttt{dpkg}) and a
20{,}001-line Maven dependency tree. Lines matching a named attack pattern
(e.g., Log4Shell, path traversal, SSRF, or a CVE identifier) are labelled
\emph{attack} (7.69\%), lines with only sensitive reads \emph{suspicious}
(5.94\%), and the rest \emph{normal} (86.36\%). Regular-expression parsers map
timestamps, hosts, accounts, IP addresses, packages, and outcomes to
AMISecOnto individuals, and link packages to NVD records by CPE product name
and version range. The result is 3{,}151{,}734 RDF triples (185{,}478
subjects, 124 predicates), 85.21\% of which describe log events; further
statistics are in the repository. Vulnerabilities come from NVD. CVEs matched to the installed packages
by CPE product name and version range were manually checked against
the vendor advisories, and only the 33 confirmed CVEs were kept:
25 for Linux kernel \texttt{5.10.0}, five for \texttt{gawk}, one for
\texttt{fail2ban}, and two Java CVEs seen in the Catalina log
(\texttt{CVE-2021-44228}, \texttt{CVE-2022-22965}). Because the
matches were checked by hand, the results of CQ9 to CQ12 do not
depend on the matcher's precision. In this evaluation, the risk level is approximated by each CVE's CVSS base severity and stored as a \texttt{RiskLevel} (Low, Medium, High, Critical). CVSS base scores measure technical severity rather than contextual risk, so combining them with asset criticality (\texttt{itsmo:hasCriticality}) and observed log evidence is left for future work. CVEs without a severity label are mapped from their base score: $\geq 9.0$ Critical, $\geq 7.0$ High, $\geq 4.0$ Medium, and otherwise Low. Each result is a \texttt{rose:Risk} on the affected product, and a \texttt{RiskAssessment} links that level to the evidencing log event. The population comprises 4 levels, 33 risks (4 Critical, 15 High, 14 Medium), and 33 assessments: 482 triples.

\subsection{FAIRness Assessment and Competency Question Verification}

FAIRness was assessed with FOOPS!~\citep{garijo2021foops} on the ontology file
published in the repository\footnote{\url{https://github.com/bohlourenco/AMISecOnto/main/amiseconto/AMISecOnto.ttl}}.
AMISecOnto scored 69\% overall, with findability 4/9, accessibility 2/3,
interoperability 3/3 and reusability 7.67/9. The results show full
interoperability and strong reusability, and identify findability metadata as
the main priority for future releases. Functional coverage was verified with
CQs~\citep{monfardini2023use} derived from requirements gathered from the
expert team and a survey (see \nameref{sec:methodology}). They cover event discovery, lineage reconstruction, authentication tracing,
cross-source correlation, vulnerability exposure and severity-based risk
prioritisation. Table~\ref{tab:competency-questions} lists the 12 CQs and the
modules each exercises, together covering all five; each is implemented as a
SPARQL query in the AMISecOnto repository.

\begin{table}[t]
\centering
\caption{Competency questions for verifying AMISecOnto: number of results, SPARQL execution time, and modules exercised (A: Asset; L: Log and Event; V: Vulnerability; R: Risk Analysis; S: Software Supply-Chain).}
\label{tab:competency-questions}
\scriptsize
\setlength{\tabcolsep}{4pt}
\begin{tabular}{p{0.05\textwidth}p{0.57\textwidth}rrp{0.09\textwidth}}
\toprule
\textbf{CQ} & \textbf{Competency question} & \textbf{Results} & \textbf{Time (s)} & \textbf{Modules} \\
\midrule
\multicolumn{5}{l}{\textbf{Event discovery and filtering}} \\
CQ1 & Which events occurred within a specific time range and satisfy selected filters? & 2\,491 & 0.915 & L \\
CQ2 & Which events belong to a specific application, service, host, or component? & 5\,367 & 0.279 & L, A \\
\midrule
\multicolumn{5}{l}{\textbf{Event lineage tracing}} \\
CQ3 & Which sequence of log events led to a specific error event? & 4 & 0.046 & L \\
CQ4 & Which events occurred before and after a given incident? & 3\,956 & 1.350 & L \\
\midrule
\multicolumn{5}{l}{\textbf{Authentication and access tracing}} \\
CQ5 & Which authentication attempts preceded access or privilege-escalation events? & 1\,720 & 1.028 & L, A \\
CQ6 & Which events form the timeline of a given user? & 234\,481 & 11.450 & L, A \\
\midrule
\multicolumn{5}{l}{\textbf{Application, system, and security tracing}} \\
CQ7 & Which container lifecycle events are associated with application errors? & 1\,199 & 0.288 & L \\
CQ8 & Which application requests show signs of SQL or NoSQL injection attempts? & 334 & 3.436 & L, A \\
\midrule
\multicolumn{5}{l}{\textbf{Vulnerability analysis and exposure}} \\
CQ9 & Which installed or observed software components are affected by known vulnerabilities (CVEs)? & 31 & 0.643 & S, V \\
CQ10 & Which vulnerabilities are associated with specific packages, versions, or system components? & 31 & 0.026 & V, S \\
\midrule
\multicolumn{5}{l}{\textbf{Risk assessment and incident reconstruction (NIS2-aligned)}} \\
CQ11 & Which combinations of log events and CVEs indicate a High or Critical risk? & 19 & 0.037 & L, V \\
CQ12 & Which combinations of log events and vulnerabilities indicate high-risk situations or potential compromise? & 64 & 0.046 & R, L, V \\
\bottomrule
\end{tabular}
\end{table}

\subsection{Security Event Querying and Correlation}

To answer the competency questions (CQs), we load the AMISecOnto ontology and its instance data into \textit{Apache Jena Fuseki 6.1}~\footnote{\url{https://jena.apache.org/documentation/fuseki2/}}, a SPARQL~1.1 server. The queries combine temporal constraints with event types, hosts, accounts, software components, and vulnerability information drawn from multiple log sources. The Introduction's scenario is answered by combining several of these queries. Listing~\ref{lst:authentication-atempts} shows the query that addresses the first part of the scenario (CQ5). For each failed SSH authentication, the query returns every successful \texttt{sudo} by the same account on the same host within the following hour. Because \texttt{SshLogEvent} and \texttt{SudoLogEvent} come from different logs, the query relates them through the shared host (\texttt{hasHost}) and user (\texttt{hasUser}) individuals rather than by matching strings. It keeps a \texttt{sudo} event only when its \texttt{hasEventTimestamp} falls within one hour after the failed attempt. On the loaded logs, the query returns two rows, both for the account \texttt{monitor} on host \texttt{api01}: a failed SSH attempt at 08:30 on 1~January~2026, followed by successful \texttt{sudo} commands 9\,min\,44\,s and 10\,min later. Without the time window, pairing each \texttt{sudo} with the earliest failed attempt (1~February~2025) returns 1{,}720 rows, each about eleven months apart. Similar queries answer related questions: CQ8 retrieves application requests made from a given source address, and CQ9 and CQ10 retrieve components and packages affected by known vulnerabilities. CQ9 and CQ10 depend on matching installed package versions to CPE identifiers. On a labelled sample of 41 package versions, the CPE matcher reached 100\% recall and 33\% precision: it missed no vulnerable package, but two of three matches were false positives. Full queries and checks are in the repository.

\begin{lstlisting}[language=SPARQL, float=t,
caption={SPARQL query for the introductory scenario (CQ5): each failed SSH authentication paired with every successful \texttt{sudo} by the same account on the same host within the following hour.},
label={lst:authentication-atempts}]
PREFIX :    <https://bohlourenco.github.io/AMISecOnto#>
PREFIX xsd: <http://www.w3.org/2001/XMLSchema#>

SELECT DISTINCT ?host ?account ?sshTime ?sudoTime ?gap
WHERE {
  # Failed SSH attempt.
  ?ssh a :SshLogEvent ;
       :hasHost ?hostNode ;
       :hasUser ?user ;
       :hasEventTimestamp ?sshTime ;
       :hasOutcome ?failed .
  ?failed a :Failed .

  # Successful sudo by the same user on the same host.
  ?sudo a :SudoLogEvent ;
        :hasHost ?hostNode ;
        :hasUser ?user ;
        :hasEventTimestamp ?sudoTime ;
        :hasOutcome ?ok .
  ?ok a :Successful .

  # Keep the pair only if the sudo follows within one hour.
  FILTER (?sudoTime > ?sshTime)
  BIND (?sudoTime - ?sshTime AS ?gap)
  FILTER (?gap <= "PT1H"^^xsd:dayTimeDuration)

  # Human-readable host and account names.
  ?hostNode :hasHostname ?host .
  ?user :hasUsername ?account .
}
ORDER BY ?host ?account ?sudoTime
\end{lstlisting}

\section{Discussion}
\label{sec:discussion}

AMISecOnto turns heterogeneous logs into connected evidence. Events from different sources can be related through shared hosts, accounts, addresses and software components, and linked to the vulnerabilities that affect those components. Every answer can be traced back to the log records it comes from. This sets it apart from the resources reviewed in Section~2. Log knowledge graphs such as SLOGERT~\citep{ekelhart_slogert_2021} capture events but not the vulnerabilities of the components that produce them. Vulnerability knowledge graphs such as SEPSES~\citep{kiesling2019sepses} describe vulnerabilities without saying where they are deployed or whether they were observed. AMISecOnto does not replace STIX/TAXII or MITRE ATT\&CK but adds the system-specific evidence they leave out, with NVD identifiers (CVE, CPE, CWE) linking to them. In terms of Endsley's situation awareness model~\citep{endsley_sa_1988}, the ontology supports Level~1 (perception) by bringing events from separate logs into a single, typed representation. It supports Level~2 (comprehension) by relating those events to the assets they concern and to the vulnerabilities and risks of those assets. It also provides a basis for Level~3 (projection): because events, components and vulnerabilities are explicitly connected, questions such as which exposed components have recently shown anomalous activity can be posed directly as queries. This explicit structure also helps with regulatory reporting. NIS2 Article~21~\citep{nis2} requires risk-management measures to be documented, and here the evidence behind each risk assessment can be retrieved and audited rather than reconstructed by hand. The design is largely reusable.

\section{Limitations}

Correlations depend on shared identifiers (e.g., trace IDs); without them, events may remain unlinked. Vulnerability
linking relies on package-to-CPE mappings, which can over-match or miss unlisted packages. The release also simplifies
two distinctions. One LogEvent individual represents both a log entry and its event, so duplicate reports across logs
remain separate. CVE record data is attached to the vulnerability individual, so source-specific CVSS assessments are
indistinguishable.

\section{Final Remarks}

This paper presented AMISecOnto, an OWL~2 ontology that provides the semantic schema of a cybersecurity knowledge graph for academic management information systems. Its five modules relate log events from application, security, and system sources to the assets, software components, and vulnerabilities they concern, and to risk assessment, with alignments to DOLCE, PROV-O, ITSMO, and FOAF and reuse of ROSE. The CQs and queries over synthetic F\'{e}nixEdu logs show that this representation supports cross-source questions an institution must answer when assessing and reporting incidents under NIS2. In terms of cyber situational awareness, AMISecOnto supports the perception and comprehension of security-relevant activity and provides a structured basis for projection. Future work will focus on automated pipelines for real-world AMIS deployments, continuously ingesting logs, security alerts, and vulnerability feeds to support NIS2-aligned risk assessment and compliance monitoring. To strengthen projection, we plan to link events to ATT\&CK techniques and vulnerabilities to exploit-likelihood scores, and combine OWL, SHACL validation, graph learning, and large language models for querying, explanation, and decision support, alongside dashboards for incident investigation and vulnerability management. Extensions include UCO and STIX/TAXII interoperability and larger-scale evaluations.

\section{Resource Availability Statement}

AMISecOnto is an open semantic cybersecurity resource providing its OWL/Turtle ontology, SPARQL CQs, a synthetic log corpus, and documentation. It is available on GitHub\footnote{\url{https://github.com/bohlourenco/AMISecOnto}}\footnote{\url{https://raw.githubusercontent.com/bohlourenco/AMISecOnto/main/amiseconto/AMISecOnto.ttl}}and archived on Zenodo~\footnote{\url{https://zenodo.org/records/23810114}} under the CC~BY~4.0 licence. In line with the FAIR principles~\citep{wilkinson2016fair}, the ontology is interoperable through its use of RDF, OWL and SPARQL, and reusable thanks to its open licence, documentation, example SPARQL queries and synthetic corpus

\section{Declaration of Use of Generative AI}

This work used generative AI for language refinement and clarity. All ideas, analyses, and conclusions are the authors’ own. AI-assisted outputs were reviewed to ensure accuracy and academic integrity.

\begin{acks}
We thank the researchers at INESC-ID for their contributions and feedback, and the Portuguese Navy Research Center (CINAV) for its continued support.
\end{acks}

\section{Declaration of conflicting interests}
The authors declared no conflicts of interest with respect to the research, authorship, and/or publication of this article.

\section{Funding}
This work was supported by national funds through Fundação para a Ciência e a Tecnologia, I.P. (FCT) under projects UID/50021/2025 (DOI: \url{https://doi.org/10.54499/UID/50021/2025}), UID/PRR/50021/2025 (DOI: \url{https://doi.org/10.54499/UID/PRR/50021/2025}), and co-funded by the European Union through the Lisboa 2030 Programme (ERDF) and by national funds through FCT, I.P., under project no. 15018 (project SafeIaC, DOI: \url{https://doi.org/10.54499/2023.18089.ICDT}).

\end{document}